\ifdefined\pdfminorversion\pdfminorversion=7\relax\fi
\documentclass[aps,prc,reprint,letterpaper,longbibliography,
  superscriptaddress,nofootinbib,amsmath,amssymb]{revtex4-2}
\usepackage[T1]{fontenc}
\usepackage{times}
\usepackage{bm,booktabs,graphicx}
\usepackage{microtype}
\usepackage{xcolor}
\usepackage[hidelinks]{hyperref}
\hypersetup{
  pdftitle={Nonadditive tensor correlations from two- and three-nucleon forces
in symmetric nuclear matter},
  pdfauthor={Myung-Ki Cheoun, Kyoungsu Heo, and Eunja Ha},
  pdfsubject={Physical Review C Letter}
}
\newcommand{\rhozero}{\rho_{\rm ref}}
\newcommand{\fm}{\mathrm{fm}}
\newcommand{\MeV}{\mathrm{MeV}}
\newcommand{\tr}{\operatorname{Tr}}
\begin{document}
\lefthyphenmin=2 \righthyphenmin=3 \uchyph=0
\title{Nonadditive tensor correlations from two- and three-nucleon
forces\texorpdfstring{\\}{ }in symmetric nuclear matter}
\author{Myung-Ki Cheoun}
\email[Contact author: ]{cheoun@ssu.ac.kr}
\affiliation{Department of Physics and Origin of Matter and Evolution of
Galaxies (OMEG) Institute, Soongsil University, Seoul 06978, Korea}
\author{Kyoungsu Heo}
\email[Corresponding author: ]{pleasewhy@naver.com}
\affiliation{Department of Physics and Origin of Matter and Evolution of
Galaxies (OMEG) Institute, Soongsil University, Seoul 06978, Korea}
\author{Eunja Ha}
\affiliation{Department of Physics and Research Institute for Natural Science,
Hanyang University, Seoul 04763, Korea}
\begin{abstract}
\textbf{Background:} In symmetric nuclear matter near saturation,
attraction from two-pion exchange nearly cancels the short-range
repulsion within the Urbana IX (UIX) three-nucleon force.
This cancellation can mask strong tensor correlations.
\textbf{Purpose:} We ask how much binding from three-nucleon tensor
transitions depends on the two-nucleon tensor force.
\textbf{Methods:} In coupled Brueckner--Hartree--Fock
calculations we independently switch the $^3S_1\leftrightarrow{}^3D_1$
transitions from Argonne $v_{18}$ (AV18) and from the anticommutator
and commutator terms of locally reduced UIX. At each density we
keep the AV18 spectator correlations fixed and recompute the reaction
matrix and single-particle field for each setting.
\textbf{Results:} Repulsion grows faster with density than attraction
near saturation, shifting the energy minimum to lower density.
At $0.16\,\fm^{-3}$, removing the direct AV18 $S$--$D$
transition eliminates $93\%$ of the binding gained from the two
UIX transitions together. Without this AV18 transition, the
anticommutator adds little binding, while the commutator adds
even less. Both contribute strongly through interference with AV18.
\textbf{Conclusions:} A nucleon pair can enter the $D$ wave through the AV18 tensor force
and return to the $S$ wave through either UIX two-pion term, or vice versa.
Coherent interference between the AV18 and UIX tensor amplitudes
enhances the resulting binding.
\end{abstract}
\maketitle

\setlength{\abovedisplayskip}{6pt plus 2pt minus 2pt}
\setlength{\belowdisplayskip}{6pt plus 2pt minus 2pt}
\setlength{\abovedisplayshortskip}{4pt plus 2pt minus 2pt}
\setlength{\belowdisplayshortskip}{4pt plus 2pt minus 2pt}
\section{Introduction}

Nuclear saturation reflects a balance between attraction, short-range
repulsion, and many-body correlations. The Coester band illustrates how
two-nucleon (NN) interactions that reproduce the same scattering phase shifts
can yield different saturation points in Brueckner theory \cite{coester}.
Three-nucleon forces (3NFs) change this balance in both variational studies
with realistic interactions \cite{apr} and calculations based on chiral
effective field theory \cite{drischler19,jiang24}. The location and depth of the energy minimum do not reveal
how the NN force and the 3NF act on the same pair.

In symmetric nuclear matter (SNM), a neutron and a proton in the spin-triplet,
isospin-singlet channel can make a virtual transition from $^{3}S_1$ to
$^{3}D_1$ and back. The corresponding tensor correlation distinguishes SNM from
pure neutron matter (PNM) and contributes to the symmetry energy
\cite{vidana,fu25}. A weak $^3S_1\to{}^3D_1$ transition driven by
the reduced 3NF can enhance binding if the NN tensor force brings
the pair back to $^3S_1$ with a large amplitude.

Earlier $G$-matrix studies found that a 3NF can enhance the NN tensor
interaction in the medium \cite{kohno,kohnoerr}. Iterating both interactions in the same ladder
\cite{baldo03} allows either one to drive the $S\to D$ step
and the other to drive the return [Fig.~\ref{fig:paths}(a)].
Comparing total energies with and without the 3NF combines these
paths with changes in all other channels.

We therefore make two comparisons. We first vary entire 3NF
components to explain the shift of the saturation point.
We then independently switch the three
$^3S_1\leftrightarrow{}^3D_1$ amplitudes from AV18 and the
anticommutator and commutator terms of Urbana IX (UIX).
The eight settings isolate how the direct AV18 transition changes
the binding generated by the two UIX transitions.

\begin{figure*}[t]
\centering
\includegraphics[width=0.875\textwidth]{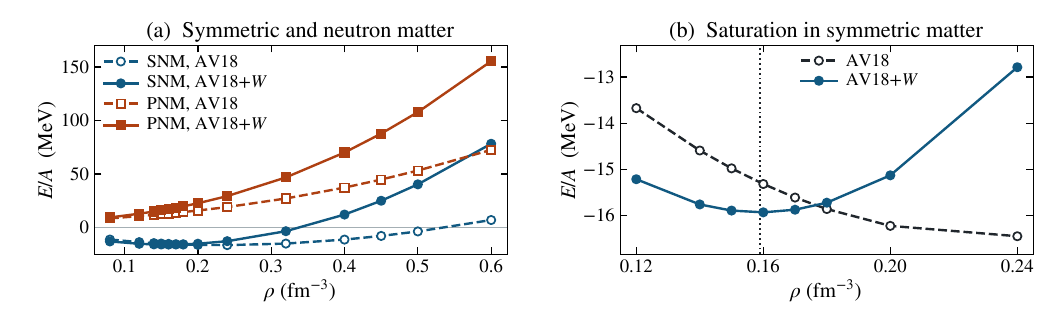}
\caption{Energy per nucleon for AV18 alone, $\mathcal E[0]$, and
for AV18 plus the reduced UIX interaction, $\mathcal E[W]$. (a) Symmetric and pure neutron matter. (b) The neighborhood of
the SNM minimum. The vertical line marks the minimum of a local quadratic fit
with $W$. Symbols show baseline calculations (Sec.~S3).}\label{fig:eos}
\end{figure*}

\section{Interactions and many-body framework}

We start from $H=\sum_i t_i+\sum_{i<j}v_{ij}+\sum_{i<j<k}V_{ijk}$.
Here $v_{ij}$ denotes the nuclear part of Argonne $v_{18}$
(AV18) \cite{av18}, with electromagnetic terms excluded, and
$V_{ijk}$ has the UIX operator structure \cite{uix95,uix97}.
Writing $V_{ijk}=V_A+V_C+V_R$, we have
\begin{align}
 V_A &= A_{2\pi}\sum_{\rm cyc}\{X_{ij},X_{jk}\}\{\tau_{ij},\tau_{jk}\},
\label{VA}\\
 V_C &= \tfrac14 A_{2\pi}\sum_{\rm
cyc}[X_{ij},X_{jk}][\tau_{ij},\tau_{jk}],\label{VC}\\
 V_R &= U_0\sum_{\rm cyc} T^2(r_{ij})T^2(r_{jk}).\label{VR}
\end{align}
Here $X_{ij}=Y(r_{ij})\sigma_{ij}+T(r_{ij})S_{ij}$, where
$Y$ and $T$ set the spin--spin and tensor strengths at separation
$r_{ij}$. We use
$\sigma_{ij}=\bm\sigma_i\cdot\bm\sigma_j$ and
$\tau_{ij}=\bm\tau_i\cdot\bm\tau_j$.
The tensor operator is $S_{ij}=3(\bm\sigma_i\cdot
\hat{\bm r}_{ij})(\bm\sigma_j\cdot\hat{\bm r}_{ij})-\sigma_{ij}$.
In the cyclic sum each nucleon serves in turn as $j$.

In the Fujita--Miyazawa mechanism \cite{fm}, $j$ is
virtually excited to a $\Delta(1232)$ during pion exchange with
$i$ and $k$. Summing the two vertex orderings retains products
symmetric in both spin and isospin or antisymmetric in both
[Supplemental Material \cite{sm}, Eqs.~(S1)--(S3)]. In the static
limit each antisymmetric part carries a relative factor $-1/2$,
giving $1/4$ in Eq.~\eqref{VC}. The contribution of $V_C$ depends
on the average over the third nucleon, the spectator.

To see why, write $X_{ij}=\bm\sigma_j\cdot\bm A_i$ and
$X_{jk}=\bm\sigma_j\cdot\bm B_k$. Pauli algebra gives
\begin{align}
 \{X_{ij},X_{jk}\}&=2\bm A_i\cdot\bm B_k,\\
 [X_{ij},X_{jk}]&=2i\bm\sigma_j\cdot(\bm A_i\times\bm B_k).
\end{align}
The same algebra applies to isospin [Eqs.~(S4) and (S5)].
In $V_C$ each nucleon carries one spin and one isospin Pauli
matrix. Both are traceless, so averaging over an uncorrelated
spectator in SNM gives zero for the direct term. Correlations or
exchange can supply extra matrices and yield a nonzero trace.

In SNM we reduce each component $\alpha=A,C,R$ separately,
\begin{equation}
 W_\alpha=\frac{\rho}{3}\int d^3r_3\,
 {\cal P}_H\!\left[\frac{\tr_3(F V_\alpha F D_3)}{4}\right],
 \label{fold}
\end{equation}
where $F=\{f_{13},f_{23}\}/2$.
The operators $f_{13}$ and $f_{23}$ correlate spectator 3
with active nucleons 1 and 2, respectively. Each contains a
central function $f_{ST}(r_{i3})$ for pair spin $S$ and
isospin $T$, and a tensor term $f_{tT}(r_{i3})S_{i3}$ for spin
triplets. At each density and composition we fit these functions
to pair amplitudes calculated with AV18 alone, preserving the
relative $S$--$D$ sign
[Sec.~S2, Eqs.~(S6)--(S8), Fig.~S1]. The resulting $F$ stays
fixed across all eight settings.

The local exchange weight
$D_3=1-\sum_{i=1,2}\ell^2(k_Fr_{i3})P_{i3}^{\sigma\tau}$
retains the direct term and subtracts exchange of the spectator
with either active nucleon. The squared Slater function
$\ell^2(x)=[3j_1(x)/x]^2$ approximates spatial exchange at
Fermi momentum $k_F$, while $P_{i3}^{\sigma\tau}$ exchanges spin
and isospin [Eq.~(S9)].
The trace divided by four averages the spectator spin and
isospin in SNM. The projection $\mathcal P_H$ takes real coefficients on
$\{1,\sigma_{12},S_{12}\}\otimes\{1,\tau_{12}\}$
using the normalized trace in Eq.~(S10).
The factor $1/3$ compensates
for counting each triplet once for each active pair in the direct Hartree--Fock
energy. This approximation retains selected correlations and exchange terms of
a spectator average \cite{lovato}. It omits exact spatial exchange and the full
linked-cluster normalization.

\begin{figure*}[t]
\centering
\includegraphics[width=0.875\textwidth]{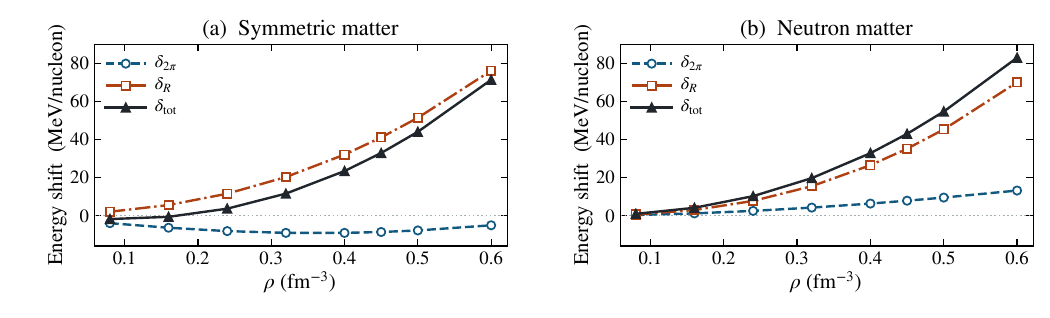}
\caption{Energy shifts per nucleon, $\delta_X=\mathcal E[X]-\mathcal E[0]$,
relative to AV18 alone at the same density and composition in (a) SNM
and (b) PNM (Sec.~S3). The shifts from two-pion exchange, repulsion, and full UIX
all include NN--3NF interference.}\label{fig:components}
\end{figure*}

The pair interaction $\mathcal V=v+W$, where $W=W_A+W_C+W_R$, enters the
continuous-choice Brueckner--Hartree--Fock (BHF) equations \cite{baldo,song},
\begin{align}
 G&={\cal V}+{\cal V}RG,\qquad
 R=\frac{\overline Q}{\omega-\overline e_{12}+i0^+}, \label{BG}\\
 U_a&=\sum_b n_b\,{\rm Re}\langle ab|G(e_a+e_b)|ab\rangle_{\rm AS}.\label{field}
\end{align}
Here $e_a=t_a+U_a$, $n_b$ is the occupation, and $\omega$ is the starting
energy. We use $U$ on both sides of the Fermi surface
(continuous choice). The propagator $R$ carries the intermediate
pair. The angle-averaged Pauli projector $\overline Q$ admits
only unoccupied states, and $\overline e_{12}$ is the mean
pair energy over allowed directions.

For a trial $U$ we discretize the relative momentum on
a mesh of quadrature nodes $q_i$ with weights $w_i$. For each
total momentum and starting energy we solve the coupled linear
system $(1-\mathcal V R)G=\mathcal V$, absorbing $w_iq_i^2$
into each diagonal element of $R$ [Eq.~(S12)]. We update $U$
on the momentum mesh via Eq.~\eqref{field}, rebuild $R$, and
repeat to convergence for each interaction in the normal phase.
We do not feed the resulting pair amplitudes back into
Eq.~\eqref{fold}. Reference~\cite{zuo04} illustrates how to
iterate the correlations as well.

For $N_{\rm B}=\sum_a n_a$ nucleons in volume $\Omega$, the
energy per nucleon $\mathcal E=\sum_a n_a(t_a+U_a/2)/N_{\rm B}$
remains finite as $N_{\rm B},\Omega\to\infty$ at fixed density
$\rho=N_{\rm B}/\Omega$.
We include no extra triplet factor or rearrangement term.

We interpolate between the original UIX and BHF reference
strengths \cite{baldo03} using their SNM energies at
$\rhozero=0.16\,\fm^{-3}$ and a target of $-16$ MeV per nucleon
[Eq.~(S11)]. The resulting $(A_{2\pi},U_0)=(-0.03107427,
0.00283943)$ MeV gives $-15.93$ MeV per nucleon on the baseline
grid. Neither slope nor curvature enters the fit. We use this
set at every density in both systems.

\section{Three-nucleon forces and nuclear saturation}

At $\rhozero$ the SNM curves in Fig.~\ref{fig:eos}(b) differ
by less than 1 MeV per nucleon. AV18 alone gives its lowest
sampled energy at $0.24\,\fm^{-3}$. UIX moves the minimum close
to $\rhozero$.

Figure~\ref{fig:components} shows
$\delta_X=\mathcal E[X]-\mathcal E[0]$, where $\mathcal E[X]$
is the converged energy per nucleon for $v+X$ and $v$ denotes
AV18 without electromagnetic terms. We define $W_{2\pi}\equiv W_A+W_C$. Adding $W_{2\pi}$, $W_R$, or
their sum $W$ in all retained partial waves gives $\delta_{2\pi}$,
$\delta_R$, or $\delta_{\rm tot}=\mathcal E[W]-\mathcal E[0]$, respectively.
Each shift includes NN--3NF interference. At fixed $R$, the
second-order terms $vRX$ and $XRv$ in the expansion of Eq.~\eqref{BG}
survive the AV18 subtraction. The full shifts also include higher-order
scattering and the readjustment of $U$.

At $\rhozero$, two-pion exchange adds about 6 MeV of binding per
nucleon in SNM. Repulsion removes nearly as much.
Nonadditivity is the difference between the joint
energy shift and the sum of the separate shifts. For the full
UIX components it is small,
$\delta_{\rm mix}=\delta_{\rm tot}-\delta_{2\pi}-\delta_R
=+0.165$ MeV per nucleon [Eq.~(S14)].
At fixed $R$, the second-order term in the formal ladder
expansion of Eq.~\eqref{BG} already contains
$W_{2\pi}R W_R+W_R R W_{2\pi}$. These mixed terms arise only
when both components act in the same ladder. Repeated scattering
and the self-consistent response of $U$ further modify the shift.
The positive $\delta_{\rm mix}$ means that the two components
together produce slightly less attraction than the sum of their
separate shifts.

At fixed composition $P=\rho^2d\mathcal E/d\rho$.
Subtracting the AV18 pressure $P_{\rm NN}$ gives
\begin{equation}
 P-P_{\rm NN}=\rho^2\frac{d\delta_{\rm tot}}{d\rho}.
 \label{pressure}
\end{equation}
Near $\rhozero$ the repulsive shift increases faster than the
magnitude of the attractive shift. At $\rhozero$, UIX lowers the energy by only $0.61$ MeV
per nucleon but raises the pressure by $0.83\,\MeV\,\fm^{-3}$.
This offsets the negative AV18 pressure and places the fitted
SNM minimum at $0.159\,\fm^{-3}$.

In PNM both components raise the energy over the sampled densities. A neutron
pair cannot occupy the isosinglet $^{3}S_1$--$^{3}D_1$ channel. Moreover, both
pair isospin operators in Eq.~\eqref{VC} act as the identity on three neutrons,
so their commutator vanishes. The PNM--SNM energy difference also
reflects changes in phase space and other partial waves. In SNM at $\rhozero$, the mixed response is much larger when we isolate the
AV18 and UIX tensor transitions in the coupled $^3S_1$--$^3D_1$
channel (Sec.~\ref{sec:tensor}).

\section{Nonadditive tensor correlations}\label{sec:tensor}

\paragraph*{Tensor matrix elements.}
In the ordered $(^{3}S_1,{}^{3}D_1)$ basis,
\begin{equation}
 S_{12}=\begin{pmatrix}0&\sqrt{8}\\\sqrt{8}&-2\end{pmatrix}.
\end{equation}
With a vanishing $SS$ element the tensor force connects an incident $S$ wave
only to the $D$ wave. Denote the partial-wave blocks of $\mathcal V$ by
$V_{LL^\prime}$. For a local tensor coefficient $v_t^{(0)}$ in the isosinglet
channel the transition block is
\begin{equation}
 V_{SD}(k',k)=\frac{2\sqrt{8}}{\pi}\int_0^\infty dr\,r^2
 j_0(k'r)v_t^{(0)}(r)j_2(kr).
 \label{rad}
\end{equation}
The first index labels the outgoing wave, so $V_{DS}(k',k)=V_{SD}^*(k,k')$.
Since $\tau_{12}=-3$ for $T=0$, the radial combination is $v_t-3v_{t\tau}$ for
the charge-independent NN tensor and $w_S-3w_{S\tau}$ for each reduced term in
the notation of Sec.~S3.

\begin{figure*}[t]
\centering
\includegraphics[width=0.95\textwidth]{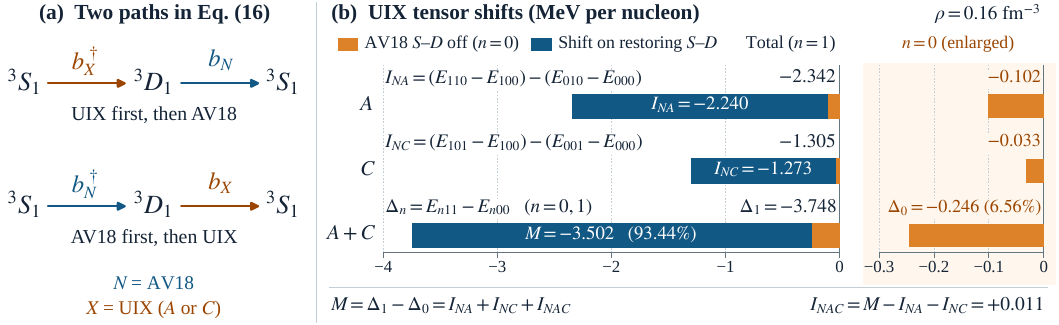}
\caption{(a) The upper and lower paths follow the first and
second terms of Eq.~\eqref{paths}, respectively, with arrows read
from left to right. (b) Energy shifts relative to $E_{n00}$ at $\rhozero$ on the
refined grid. Orange segments (enlarged at right) show the shifts
with the direct AV18 $S$--$D$ transition off ($n=0$). Blue segments
show the changes $I_{NA}$, $I_{NC}$, and $M$ on restoring it, from
top to bottom. The full bars give the shifts at $n=1$. In the bottom
row, the orange and blue segments represent $\Delta_0$ and $M$,
respectively, and sum to $\Delta_1$. Differences are rounded after
subtraction.}\label{fig:paths}
\end{figure*}

Denote the AV18 tensor block $v_{SD}$ by $b_N$ and the
$SD$ blocks of $W_A,W_C,W_R$ by $b_A,b_C,b_R$, respectively.
We vary
\begin{equation}
 V_{SD}=b_R+n b_N+a b_A+c b_C,\quad V_{DS}=V_{SD}^\dagger,
 \label{switches}
\end{equation}
with $n,a,c\in\{0,1\}$.
Although $V_R$ is spin independent, tensor correlations in the spectator
operator $F$ of Eq.~\eqref{fold} can induce $b_R$ in $W_R$. We retain the full
$W_R$, including $b_R$, in all eight settings. Its interference with the
switched transitions can still affect the energy differences.
All diagonal blocks and other channels also remain
unchanged. Setting $n=0$ removes only the direct
AV18 transition and its adjoint. The AV18 tensor correlations in
$F$ remain in the reduced interaction [Sec.~S4, Eq.~(S15)].

\paragraph*{Two paths through the $D$ wave.}
At fixed spectrum, $R=\mathrm{diag}(R_S,R_D)$ in
Eq.~\eqref{BG} propagates a Pauli-allowed intermediate pair
without changing its orbital angular momentum. Only $V_{SD}$
and $V_{DS}$ connect the two waves. Eliminating $G_{DS}$ for an
incident $S$ wave [Eqs.~(S16) and (S17)] gives
\begin{align}
 G_{SS}&=\widetilde V_{SS}+\widetilde V_{SS}R_SG_{SS},\\
 \widetilde V_{SS}&=V_{SS}+V_{SD}\mathcal R_D V_{DS},\label{schur}\\
 \mathcal R_D&=R_D(1-V_{DD}R_D)^{-1}.
\end{align}
Thus $\mathcal R_D$ includes repeated $DD$ scattering. Expanding the product in
Eq.~\eqref{schur} gives, for $X=A,C$, the two terms
[Sec.~S4, Eq.~(S18)]
\begin{equation}
 b_N\mathcal R_D b_X^\dagger+b_X\mathcal R_D b_N^\dagger .
 \label{paths}
\end{equation}
Read Eq.~\eqref{paths} from right to left. In the upper path
of Fig.~\ref{fig:paths}(a), $b_X^\dagger$ takes $S$ to $D$,
$\mathcal R_D$ propagates the pair, and $b_N$ returns it to $S$.
The lower path interchanges the two forces.
Paths with the same force acting twice, such as
$b_X\mathcal R_D b_X^\dagger$, remain in the calculation.

\begin{figure*}[t]
\centering
\includegraphics[width=0.875\textwidth]{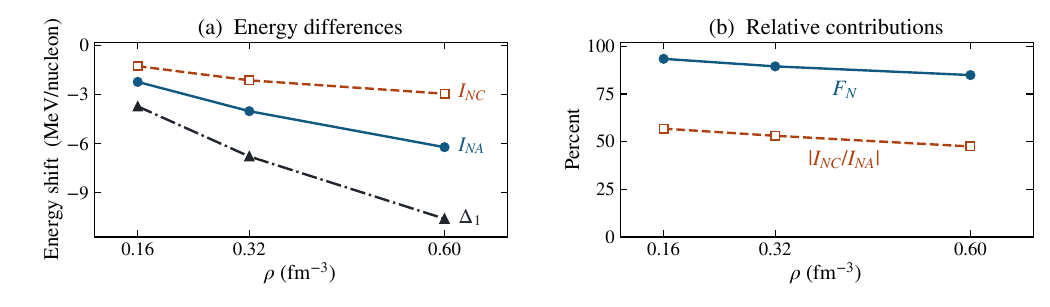}
\caption{Density dependence of (a) the two mixed differences and the joint
shift $\Delta_1$ and (b) the NN-dependent fraction $F_N$ and the relative
strength of the commutator response, $|I_{NC}/I_{NA}|$.
Here $F_N=1-\Delta_0/\Delta_1$ is the fraction of the joint
binding gain lost when the AV18 $S$--$D$ transition is removed.
Lines connect baseline results.}\label{fig:density}
\end{figure*}

Consider one intermediate level separated from the incident pair by an energy
gap $d>0$. With the other pion term off, adding $b_X$ in the absence of $b_N$
changes the induced interaction by $-(|b_X|^2+2\,{\rm Re}\,b_R b_X^*)/d$.
Restoring the NN transition adds a cross term $-2\,{\rm Re}\,b_N b_X^*/d$ to
this change. A small amplitude enters linearly here, multiplied by the large NN
amplitude. For amplitudes of the same sign the two paths reinforce the
attraction. Reversing the relative sign reverses the interference. In the
medium, the momentum overlap, Pauli blocking, and energy denominators all enter
this balance.

Even a local tensor interaction induces a nonlocal contribution
to Eq.~\eqref{schur}. In coordinate space it has the form
$V_{SD}(r')\mathcal R_D(r',r;\omega)V_{DS}(r)$. The pair can leave the $S$ wave
at one separation and return at another. This dynamical nonlocality is distinct
from the spatial exchange approximated in Eq.~\eqref{fold}.
We checked the radial transforms, including the $S$--$D$
projection in Eq.~\eqref{rad}, for calibrated UIX. The largest
relative error in the Frobenius norm over 42 blocks was
$1.68\times10^{-15}$ (Sec.~S5), consistent with roundoff.

\paragraph*{Mixed energy differences.}
Let $E_{nac}$ be the converged energy per nucleon for Eq.~\eqref{switches}.
The three zeros in $E_{000}$ turn off only the selected
transitions. The diagonal UIX terms, $W_R$ and all other channels
remain. The AV18 reference $\mathcal E[0]$ retains the direct
AV18 transition and omits UIX entirely. The two UIX pion
transitions together shift the energy by $\Delta_0$ with $b_N$ off and
$\Delta_1$ with $b_N$ on. Their difference $M$ measures how
much the joint shift depends on $b_N$,
\begin{align}
 \Delta_n&=E_{n11}-E_{n00}, \qquad n=0,1,\\
 M&=\Delta_1-\Delta_0=I_{NA}+I_{NC}+I_{NAC}.\label{M}
\end{align}
The two mixed differences $I_{NA}$ and $I_{NC}$ in Fig.~\ref{fig:paths}(b) account
for nearly all of $M$. The small residual $I_{NAC}$ shows that
restoring $b_N$ barely changes the nonadditivity between $A$ and $C$
[Eqs.~(S19)--(S22)].

In the mixed kernel difference at fixed $R$,
$b_X\mathcal R_D b_X^\dagger$ cancels because it is independent
of $n$. Both paths in Eq.~\eqref{paths} survive. Hartree--Fock
theory at fixed occupations gives $M=0$ by linearity. The coupled
ladder at fixed spectrum already gives attractive $NA$ and $NC$
differences in the channel potential energy (Sec.~S4). The
converged $M$ includes repeated scattering and changes in $U$.

The fraction of the joint binding gain that disappears
when we remove $b_N$ at fixed spectator correlations is
\begin{equation*}
 F_N\equiv\frac{M}{\Delta_1}
       =1-\frac{\Delta_0}{\Delta_1}.\tag{18a}\label{fraction}
\end{equation*}
At $\rhozero$ the refined grid gives $\Delta_0=-0.246$
and $\Delta_1=-3.748$ MeV per nucleon [Fig.~\ref{fig:paths}(b)],
hence $F_N=93.44\%$ using unrounded energies. The denominator
is the joint shift from the two UIX pion transitions. Thus
$F_N$ measures their dependence on $b_N$, including the response
of $U$. It is not a fraction of the net UIX energy shift.

The $C$ row of Fig.~\ref{fig:paths}(b) illustrates the
amplification. With $b_A$ off, the commutator lowers the energy
by only $0.033$ MeV per nucleon without $b_N$ and by $1.305$ MeV
with $b_N$. Its mixed attraction therefore exceeds half that of
the anticommutator. The factor $1/4$ in Eq.~\eqref{VC} cannot
predict this ratio because the spectator trace weights the two
operators differently and $\mathcal R_D$ connects each to $b_N$.

To relate the net UIX shift in Fig.~\ref{fig:components}(a) to the two selected tensor
transitions, we add and subtract $E_{100}$ on the same grid. Since
$E_{111}=\mathcal E[W]$, we obtain
\begin{equation}
 \begin{aligned}
 \delta_{\rm tot}
  &= E_{111}-\mathcal E[0]\\
  &= \underbrace{[E_{100}-\mathcal E[0]]}_{\text{UIX background}}
    +\underbrace{[E_{111}-E_{100}]}_{\Delta_1}.
 \end{aligned}
 \label{bridge}
\end{equation}
In $E_{100}$ we retain AV18 and switch off only the selected
$S$--$D$ blocks of $W_A$ and $W_C$ and their adjoints.
The background therefore includes $W_R$ and the remaining
two-pion terms.
At $\rhozero$ on the baseline grid, this background raises
the energy by $3.111$ MeV per nucleon. Restoring the two transitions
lowers it by $3.725$ MeV per nucleon, leaving
$\delta_{\rm tot}=-0.614$ MeV per nucleon [Fig.~S2(b)].

\paragraph*{Density and interaction dependence.}
On the baseline grid, $F_N$ in Eq.~\eqref{fraction} falls from $93\%$
at $\rhozero$ to $85\%$ at $0.60\,\fm^{-3}$ [Fig.~\ref{fig:density}(b)].
Although $|M|$ grows, a larger fraction of the binding survives
without $b_N$ because $|\Delta_0|$ grows faster in relative terms
than $|\Delta_1|$.
The ratio $|I_{NC}/I_{NA}|$ also decreases.
From $0.32$ to $0.60\,\fm^{-3}$ the full two-pion shift in
SNM [Fig.~\ref{fig:components}(a)] becomes less attractive overall,
even as the mixed tensor attraction grows. That shift includes diagonal
terms and other partial waves and is evaluated without $W_R$.

The original UIX strengths give less binding at $\rhozero$.
On the refined grid ($J_{\max}=8$ versus 7 on the baseline
grid), $F_N$ exceeds $93\%$ for both strength sets. For the original strengths in
case $100$, one further iteration brought the difference from the
archived solver below $10^{-7}$ MeV (Sec.~S5).

\paragraph*{Discussion.}
At $\rhozero$ the bound-state pole enhances $G$ at small pair
momenta. Because this region occupies little phase space, the
pole contributes only about $-2$ eV per nucleon directly to $M$
on the converged spectra (Sec.~S5). For the sign test we hold the spectrum fixed at
its $111$ value and reverse $b_A$ and $b_C$ together. Their joint
shift in the coupled-channel potential energy changes from
attractive to repulsive with $b_N$ present and stays attractive
without it. This sign dependence supports coherent NN--3NF interference.
Triplet counting fixes the factor $1/3$ in Eq.~\eqref{fold} for
the direct Hartree--Fock energy but does not constrain the
off-diagonal $S$--$D$ strength.
At $\rhozero$ we rescaled only the UIX $SD$ and $DS$
blocks, including $b_R$ and its adjoint. Repeating all eight
calculations at five scale factors from $0.8$ to $1.2$ gave
$F_N>92\%$ throughout. This tests the stability of the fraction
while leaving the absolute tensor normalization uncertain.

\section{Conclusions and outlook}

In symmetric nuclear matter, the AV18 tensor amplitude
interferes coherently with the anticommutator and commutator
amplitudes of UIX two-pion exchange. Either interaction can drive the $S\to D$ transition, with the
other returning the pair to the $S$ wave. The
resulting attraction helps offset the short-range UIX repulsion.
Near saturation the repulsion grows faster with density than
the attraction. This shifts the minimum to $0.159\,\fm^{-3}$,
close to the empirical saturation density.
Pure neutron matter lacks this isosinglet channel and shows no
such minimum over the densities studied.

Our interference analysis applies to the selected transitions at fixed
spectator correlations. Updating them for each setting would allow the
reduced interaction itself to change. The size of this feedback and
the effect of nonlocal spectator exchange remain open. The same
analysis could resolve the $c_1$, $c_3$, and $c_4$ terms of a chiral
3NF. In neutron matter the relevant channels include
$^3P_2$--$^3F_2$. Applications to neutrino emission would also require
consistent weak vertices and scattering amplitudes
\cite{leinsontrip,lykasov}.

\begin{acknowledgments}
\interlinepenalty=10000\relax
K. Heo and M.-K. C. acknowledge support from the~NRF under Grant No.
RS-2024-00460031. M.-K. C. was also supported by the~NRF Basic Science Research
Program under Grant Nos. RS-2021-NR060129 and RS-2025-16071941.
\end{acknowledgments}

\section*{Data availability}
\clubpenalty=10000\relax\widowpenalty=10000\relax
The numerical data supporting the findings of this study, including
the unrounded energies for all eight transition settings, are available
from the corresponding author upon reasonable request.

\section*{AI Use Disclosure}
At the authors' direction, OpenAI ChatGPT (GPT-6, Codex)
assisted with the analysis described in Sec.~II,
the strength comparison, literature review, interpretation,
figure preparation.

\end{document}


\lefthyphenmin=2 \righthyphenmin=3 \uchyph=0
\title{Supplemental Material for\texorpdfstring{\\}{} Nonadditive tensor
correlations from two- and three-nucleon forces\texorpdfstring{\\}{ }in
symmetric nuclear matter}
\author{Myung-Ki Cheoun}
\email[Contact author: ]{cheoun@ssu.ac.kr}
\affiliation{Department of Physics and Origin of Matter and Evolution of
Galaxies (OMEG) Institute, Soongsil University, Seoul 06978, Korea}
\author{Kyoungsu Heo}
\email[Corresponding author: ]{pleasewhy@naver.com}
\affiliation{Department of Physics and Origin of Matter and Evolution of
Galaxies (OMEG) Institute, Soongsil University, Seoul 06978, Korea}
\author{Eunja Ha}
\affiliation{Department of Physics and Research Institute for Natural Science,
Hanyang University, Seoul 04763, Korea}
\maketitle
\section{Two-pion exchange in Urbana IX}
Equation and figure numbers without the prefix S refer to the Letter.
For the Urbana IX (UIX) interaction~\cite{uix97}, let $x=\mu r$,
$\xi=1-\exp(-cr^2)$, $\mu=0.7\,\fm^{-1}$, and $c=2.1\,\fm^{-2}$.
The radial functions in Eqs.~(1)--(3) are
\begin{equation}\label{radial}
 Y=\frac{e^{-x}}{x}\xi,\qquad
 T=\left(1+\frac3x+\frac3{x^2}\right)\frac{e^{-x}}{x}\xi^2 .
\end{equation}
Both vanish at the origin. With $S_{ij}=3(\bm\sigma_i\cdot\hat{\bm r}_{ij})
(\bm\sigma_j\cdot\hat{\bm r}_{ij})-\sigma_{ij}$, the vector in Eq.~(4) is
$\bm A_i=(Y_{ij}-T_{ij})\bm\sigma_i+
3T_{ij}\hat{\bm r}_{ij}(\bm\sigma_i\cdot\hat{\bm r}_{ij})$.
Replacing $i$ by $k$ gives $\bm B_k$.

The two pion vertices can act in either order on nucleon $j$ in
the Fujita--Miyazawa mechanism~\cite{fm}. Write $X=X_{ij}$, $Y'=X_{jk}$,
$a=\tau_{ij}$, and $b=\tau_{jk}$. Since spin and isospin operators commute
with each other,
\begin{equation}\label{order}
 XaY'b+Y'bXa=\tfrac12\big(\{X,Y'\}\{a,b\}+[X,Y'][a,b]\big).
\end{equation}
The relative weight in UIX follows from the static intermediate
$\Delta$. In nucleon space the transition matrices satisfy
\begin{equation}\label{transition}
 \mathcal S_\alpha^\dagger\mathcal S_\beta
 =\tfrac23\delta_{\alpha\beta}-\tfrac{i}{3}\epsilon_{\alpha\beta\gamma}
 \sigma^\gamma,
 \quad
 \mathcal T_\alpha^\dagger\mathcal T_\beta
 =\tfrac23\delta_{\alpha\beta}-\tfrac{i}{3}\epsilon_{\alpha\beta\gamma}
 \tau^\gamma .
\end{equation}
Relative to the symmetric part, each antisymmetric part carries
$-1/2$ times its Pauli counterpart. The product gives $1/4$.
Using $\{a,b\}=2\tau_{ik}$ and
$[a,b]=2i\bm\tau_j\cdot(\bm\tau_i\times\bm\tau_k)$ with Eqs.~(4) and (5) gives
\begin{align}
 V_A&=4A_{2\pi}\sum_{\rm cyc}(\bm A_i\cdot\bm B_k)\tau_{ik},\label{VA}\\
 V_C&=-A_{2\pi}\sum_{\rm cyc}
 [\bm\sigma_j\cdot(\bm A_i\times\bm B_k)]
 [\bm\tau_j\cdot(\bm\tau_i\times\bm\tau_k)] .\label{VC}
\end{align}
Each nucleon in $V_C$ carries a single spin and a single isospin
matrix. Its uncorrelated direct trace over any spectator vanishes.
Exchange or correlations can make the trace nonzero.

\begin{figure*}[t]
\centering
\includegraphics[width=.95\textwidth]{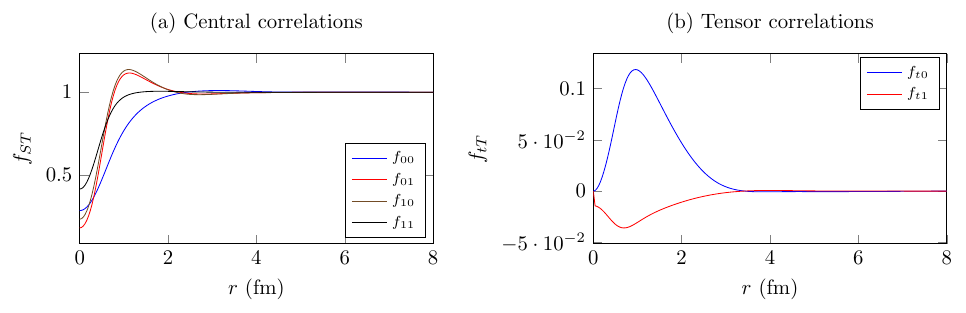}
\caption{Reference correlations in symmetric nuclear matter at
$\rho_{\rm ref}=0.16\,\fm^{-3}$. At each $r$ we fit the signed AV18
pair amplitudes by minimizing Eq.~\eqref{lsq}. Panel (a) shows one
central function for each $(S,T)$ channel. Panel (b) shows the two
tensor functions for $S=1$. All eight transition settings use the same
spectator correlations, with $G$ and $U$ converged separately in each case.}\label{fig:corr}
\end{figure*}

\section{Reference correlations and spectator average}
At each density and composition we solve the continuous-choice
Brueckner--Hartree--Fock (BHF) equations with AV18 alone~\cite{av18}
to obtain $G^{\rm ref}$. For an incident partial wave $L'$ with relative
momentum $p$ and total momentum $K$, the correlated pair wave is
\begin{equation*}
 \psi^{\rm ref}_{LL'}(r;p,K)=\delta_{LL'}j_{L'}(pr)
       +\delta\psi_{LL'}(r;p,K),
\end{equation*}
where the correction to the free wave is
\begin{equation}\label{dpsi}
 \delta\psi_{LL'}=\int dq\,q^2j_L(qr)
 \frac{\overline Q(q,K)G^{\rm ref}_{LL'}(q,p;K,\omega)}
 {\omega-\overline e_{12}(q,K)} .
\end{equation}
Our convention for the defect function is $\eta=-\delta\psi$.

We approximate this wave locally with a central function
$f_{ST}(r)$ and a tensor function $f_{tT}(r)$,
\begin{equation}\label{fit}
 \begin{aligned}
 \psi^{\rm fit}_{LL'}(r;p,K)
 &=\big[f_{ST}(r)\delta_{LL'}\\[-2pt]
 &\quad+f_{tT}(r)\langle S_{12}\rangle_{LL'}\big]j_{L'}(pr),
 \end{aligned}
\end{equation}
where $\langle S_{12}\rangle_{LL'}=\langle LSJ|S_{12}|L'SJ\rangle$.
For an incident $^3S_1$ wave, Eq.~\eqref{fit} gives
\begin{equation*}
 \begin{pmatrix}\psi_S^{\rm fit}\\[2pt]\psi_D^{\rm fit}\end{pmatrix}
 =\begin{pmatrix} f_{10}(r)\\[2pt]\sqrt{8}\,f_{t0}(r)\end{pmatrix}j_0(pr).
\end{equation*}
The central correlation rescales the incident $S$ wave. The tensor
correlation generates a $D$ wave through
$\langle{}^3D_1|S_{12}|{}^3S_1\rangle=\sqrt{8}$.
Fitting the amplitudes preserves their relative sign.

At each $r$ and for each $(S,T)$ channel we determine the radial functions by minimizing
\begin{equation*}
 \chi^2_{ST}(r)=\sum_\gamma w_\gamma
 \left|\psi_\gamma^{\rm ref}(r)-\psi_\gamma^{\rm fit}(r)\right|^2 .
 \tag{S7a}\label{lsq}
\end{equation*}
The index $\gamma$ runs over the selected hole-pair momenta and
partial waves. The weights include the quadrature factors and
$(2J+1)K^2p^2H(p,K)$, where $H$ is the fraction of orientations
with both nucleons in the Fermi sea. A common nonzero normalization of
the two amplitudes leaves the fit unchanged.

For each $T$, the spin-singlet fit gives one central function.
In the spin-triplet fit we determine the central and tensor functions
together. Repeating the fit at successive separations gives the four
central curves in Fig.~\ref{fig:corr}(a) and the two tensor curves in
Fig.~\ref{fig:corr}(b).

In symmetric nuclear matter (SNM) we include the $^1S_0$, $^1P_1$,
$^1D_2$, $^3S_1$--$^3D_1$, $^3D_2$, $^3D_3$--$^3G_3$,
$^3P_0$, $^3P_1$, and $^3P_2$--$^3F_2$ channels. We fit at
$0.02\,\fm$ intervals up to $6\,\fm$. From 6 to 8 fm we multiply
the values of $f_{ST}-1$ and $f_{tT}$ at 6 fm by $1-3z^2+2z^3$,
where $z=(r-6\,\fm)/(2\,\fm)$. This brings $f_{ST}$ and $f_{tT}$
smoothly to their uncorrelated limits of 1 and 0, respectively.

These six functions determine the spectator correlation operator
$F\equiv F_{123}$ in Eq.~\eqref{corr}.

The spin projectors are $P^0_{ij}=(1-\sigma_{ij})/4$ and
$P^1_{ij}=(3+\sigma_{ij})/4$. Replacing $\sigma$ by $\tau$ gives
the isospin projectors. The pair and spectator operators are
\begin{equation}\label{corr}
 f_{ij}=\sum_{ST}f_{ST}P^S_{ij}P^T_{ij}
       +\sum_T f_{tT}S_{ij}P^T_{ij},\quad
 F=\tfrac12\{f_{13},f_{23}\}.
\end{equation}
Completeness gives $f_{ij}=F=1$ when $f_{ST}=1$ and $f_{tT}=0$.
Exchange still acts through $P_{i3}^{\sigma\tau}=(1+\sigma_{i3})(1+\tau_{i3})/4$.
The direct contribution has unit weight. To approximate
the exchange of spectator 3 with $i=1,2$, we multiply the
spin--isospin swap by the squared Slater function for that
separation and subtract it. This gives the local exchange weight
\begin{equation}\label{exchange}
 D_3=1-\sum_{i=1,2}\ell^2(k_Fr_{i3})
 P_{i3}^{\sigma\tau},
 \quad \ell(x)=\frac{3j_1(x)}{x}.
\end{equation}
In SNM, $k_F=(3\pi^2\rho/2)^{1/3}$. We expand $W_\alpha=\sum_b
w_{\alpha b}O_b$ in the ordered basis
$(1,\tau_{12},\sigma_{12},\sigma_{12}\tau_{12},S_{12},S_{12}\tau_{12})$.
For $N_b=\tr_{12}O_b^2/16=(1,3,3,9,6,18)$, Eq.~(6) gives
\begin{equation}\label{project}
 w_{\alpha b}=\frac{\rho}{3N_b}\int d^3r_3\,
 {\rm Re}\frac{\tr_{123}(O_bFV_\alpha FD_3)}{64}.
\end{equation}
The trace combines the spectator average $1/4$ and pair normalization
$1/16$. Taking its real part projects $\{FV_\alpha F,D_3\}/2$.
The factor $1/3$ matches the direct triplet and pair energy factors
$1/6$ and $1/2$. We apply it once. The order of operators matters because $F$ and $D_3$ need not commute.
For a spectator radius $s=r_{13}$ and polar cosine $u$ relative to
the pair axis, $r_{23}^2=s^2+r_{12}^2-2sr_{12}u$ and
$d^3r_3=2\pi s^2 ds\,du$. At $\rhozero$ the SNM integration uses
eight Gauss nodes per radial segment and 20 in $u$.
The local reduction omits the full
cyclic exchange and linked-cluster normalization~\cite{lovato}.

For pure neutron matter (PNM) we refit the reference correlations
at $k_F=(3\pi^2\rho)^{1/3}$ and retain only spin exchange. The spin trace
is divided by 8, with basis $(1,\sigma_{12},S_{12})$ and norms
$(1,3,6)$. Both pair isospin operators have eigenvalue 1 on three
neutrons, so $V_C$ vanishes.

\section{Calibration and coupled BHF equations}
Let $\bm g=(A_{2\pi},U_0)$ in MeV. The endpoints are
$\bm g_o=(-0.0293,0.0048)$ for original UIX~\cite{uix97} and
$\bm g_b=(-0.0333,0.00038)$ for the BHF reference~\cite{baldo03}.
In our reduction the corresponding SNM energies at $\rhozero$ are
$E_o=-11.721893$ and $E_b=-21.366655$ MeV per nucleon.
For $E_*=-16$ MeV per nucleon we choose
\begin{equation}\label{cal}
 \bm g=(1-t)\bm g_o+t\bm g_b,\qquad
 t=\frac{E_*-E_o}{E_b-E_o}=0.44356795 .
\end{equation}
For the endpoints we used the finer quadrature with
$J_{\max}=7$ and 257 points in the root search. We use
$\bm g=(-0.03107427,0.00283943)$ at all densities in both compositions.
The interpolation fixes one parameter. Solving the BHF equations
again gives $-15.931702$ MeV per nucleon on the baseline grid.

\begin{figure*}[t]
\centering
\includegraphics[width=.97\textwidth]{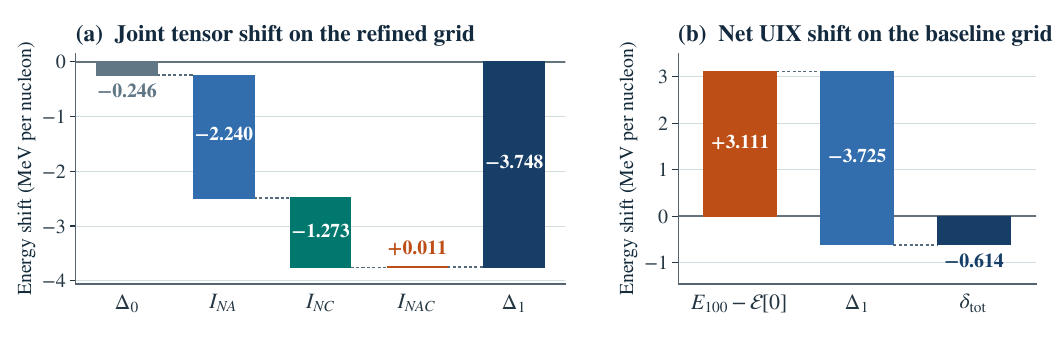}
\caption{Two energy comparisons in SNM at $\rhozero$ with calibrated UIX.
Each floating bar starts at the preceding subtotal. The dark bars give
the final shifts. (a) The mixed differences change the joint shift from
$\Delta_0$ to $\Delta_1$ on the refined grid. (b) On the baseline grid,
adding the two transitions to the background $E_{100}$ gives the net shift
from AV18 alone. Each panel uses a single grid. Labels are rounded
after subtraction.}\label{fig:shifts}
\end{figure*}

\paragraph*{From radial functions to the ladder.}
Let $s_S=2S(S+1)-3$ and $t_T=2T(T+1)-3$. For a given component
the central coefficient is $w_c=w_1+t_Tw_\tau+s_Sw_\sigma+
s_St_Tw_{\sigma\tau}$. In the coupled basis the radial matrix and
its transform are
\begin{align*}
 W_{LL'}(r)&=w_c\delta_{LL'}+
 (w_S+t_Tw_{S\tau})\langle LSJ|S_{12}|L'SJ\rangle ,\\
 W_{LL'}(k',k)&=\frac{2}{\pi}\int dr\,r^2j_L(k'r)W_{LL'}(r)j_{L'}(kr).
\end{align*}
The $T=0$ tensor coefficient is $w_S-3w_{S\tau}$ for each reduced
term. Its $SD$ transform uses $j_0(k'r)j_2(kr)$ in Eq.~(11).
The correlations in Eq.~\eqref{project}
can induce a tensor term even for the spin-independent $V_R$.

For intermediate momenta $\bm k_{1,2}=\bm K/2\pm\bm q$, $\overline Q$
is the fraction of directions with both particles outside their Fermi
seas. We average $e_{12}$ over allowed directions. At fixed field
$U$, the coupled partial waves obey
\begin{equation}\label{linear}
 (I-\mathcal V R)G=\mathcal V,\quad
 R_i=\frac{w_iq_i^2\overline Q(q_i,K)}
 {\omega-\overline e_{12}(q_i,K)+i0^+},
\end{equation}
where $w_i$ is the momentum quadrature weight. We solve the linear
system, update $U$ from Eq.~(8), and repeat. With occupations $n_a$,
kinetic energies $t_a$, and $N_{\rm B}$ particles, we use
\begin{equation}\label{energy}
 \mathcal E=\frac1{N_{\rm B}}\sum_a n_a(t_a+U_a/2),
 \qquad P=\rho^2\frac{d\mathcal E}{d\rho}
\end{equation}
at fixed composition. No extra triplet or rearrangement term enters.

\paragraph*{Saturation and pressure.}
Figure~2 varies each component in all partial waves.
In SNM at $\rhozero$ on the baseline grid, the AV18 energy and
shifts in MeV per nucleon are $\mathcal E[0]=-15.31785$,
$\delta_{2\pi}=-6.34512$, $\delta_R=+5.56632$, and
\begin{equation}\label{mix}
 \delta_{\rm mix}=\delta_{\rm tot}-\delta_{2\pi}-\delta_R=+0.16495 .
\end{equation}
A quadratic through the SNM energies at $0.15$, $0.16$, and
$0.17\,\fm^{-3}$ has the form
$\mathcal E(\rho)=\mathcal E(\rhozero)+B(\rho-\rhozero)+C(\rho-\rhozero)^2$
with $B=0.9340\,\MeV\,\fm^3$ and $C=476.3\,\MeV\,\fm^6$.
This gives $\rho_0=\rhozero-B/(2C)\simeq0.159\,\fm^{-3}$,
$K_0=18C\rho_0^2\simeq217\,\MeV$ and a pressure change of
$+0.834\,\MeV\,\fm^{-3}$ at $\rhozero$.

\section{Tensor transitions and mixed differences}
\label{sec:resp}
For each of $X=N,A,C$ let $B_X$ contain $b_X$ in the $SD$ block
and $b_X^\dagger$ in the $DS$ block, with all other entries zero.
The eight interactions of Eq.~(12) are
\begin{equation}\label{switch}
 \mathcal V_{nac}=\mathcal V_{000}+nB_N+aB_A+cB_C .
\end{equation}
The common part contains $b_R$ and its adjoint, both diagonal
blocks and every other partial wave. In $E_{000}$ we retain the UIX background but remove the
direct AV18 transition. In $\mathcal E[0]$ we retain all of AV18
and omit UIX. At a given density, keeping
$F$ fixed ensures that $\mathcal V_{1ac}-\mathcal V_{0ac}=B_N$ for
every $a,c$. Refitting $F$ would also change the reduced background.
We iterate $G$ and $U$ separately for all eight cases.

At fixed occupations the Hartree--Fock energy is linear in
$\mathcal V_{nac}$, so all mixed differences vanish. The coupled
ladder already produces mixed terms at fixed spectrum. Its first
block column satisfies
\begin{align}
 G_{SS}&=V_{SS}+V_{SS}R_SG_{SS}+V_{SD}R_DG_{DS},\label{ss}\\
 G_{DS}&=V_{DS}+V_{DS}R_SG_{SS}+V_{DD}R_DG_{DS}.\label{ds}
\end{align}
Eliminating $G_{DS}$ gives the induced kernel
$V_{SD}\mathcal R_D V_{DS}$ with
$\mathcal R_D=R_D(I-V_{DD}R_D)^{-1}$. Its mixed difference for
$N$ and $X=A,C$ is
\begin{equation}\label{cross}
 b_N\mathcal R_D b_X^\dagger+b_X\mathcal R_D b_N^\dagger .
\end{equation}
Both orders pass through the same $D$ wave. Terms such as
$b_X\mathcal R_D b_X^\dagger$ remain in the kernel and cancel
from this difference at fixed $R$. In the converged energies,
repeated scattering and changes in $U$ also contribute.

\paragraph*{From eight energies to the joint shift.}
We evaluate each difference at one density, on one grid and with
one strength set. Holding the other pion transition off, we subtract
the shift at $n=0$ from that at $n=1$. We define
\begin{align}
 I_{NA}&=E_{110}-E_{100}-E_{010}+E_{000},\label{na}\\
 I_{NC}&=E_{101}-E_{100}-E_{001}+E_{000},\label{nc}\\
 J_{AC}(n)&=E_{n11}-E_{n10}-E_{n01}+E_{n00},\label{ac}\\
 I_{NAC}&=J_{AC}(1)-J_{AC}(0).\label{nac}
\end{align}
With $\Delta_n=E_{n11}-E_{n00}$, Fig.~\ref{fig:shifts}(a) gives
\begin{align}
 M&=\Delta_1-\Delta_0=I_{NA}+I_{NC}+I_{NAC},\label{M}\\
 F_N&=M/\Delta_1=1-\Delta_0/\Delta_1 .\label{FN}
\end{align}
At $\rhozero$ on the refined grid, $\Delta_0=-0.245797$ and
$\Delta_1=-3.747626$ MeV per nucleon. Hence $M=-3.501829$ MeV
per nucleon. The fraction $F_N=93.44\%$ measures how much of
the joint transition gain disappears when $b_N$ is removed.
Both $I_{NA}$ and $I_{NC}$ add attraction. The mutual response
$J_{AC}(n)$ changes little with $n$, leaving a small positive $I_{NAC}$.
For example, $J_{AC}(0)=-0.1115$ and $J_{AC}(1)=-0.1007$ MeV
per nucleon. Equation~\eqref{nac} takes their difference. Thus the
small remainder is compatible with an attractive $A$--$C$ response
at each value of $n$.

\paragraph*{Why the net shift is smaller.}
Figure~\ref{fig:shifts}(b) evaluates Eq.~(19) of the Letter
on the baseline grid. With $E_{111}=\mathcal E[W]$,
\begin{equation}\label{bridge}
\begin{aligned}
\delta_{\rm tot}
  &=E_{111}-\mathcal E[0]\\
  &=[E_{100}-\mathcal E[0]]+\underbrace{[E_{111}-E_{100}]}_{\Delta_1}.
\end{aligned}
\end{equation}
The background retains $W_R$ and all two-pion terms except the
selected transitions and their adjoints. It raises the energy by
$3.111$ MeV per nucleon. Restoring the transitions lowers it by
$3.725$ MeV per nucleon, leaving a net shift of $-0.614$ MeV per
nucleon. The denominator in Eq.~\eqref{FN} is $\Delta_1$,
which isolates the joint shift of the two transitions.

\paragraph*{Density dependence.}
As the density rises, $|\Delta_0|$ grows faster in relative terms
than $|\Delta_1|$. The fraction $F_N$ in Eq.~\eqref{FN} therefore decreases
even though $|M|$ increases. On the baseline grid $F_N$ falls from $93.44\%$ at $\rhozero$ to $89.48\%$ at
$0.32\,\fm^{-3}$ and $84.92\%$ at $0.60\,\fm^{-3}$.

\paragraph*{Fixed-spectrum check.}
With a common spectrum at $\rhozero$, the coupled-channel potential
energy gives $I_{NA}=-2.644$ and $I_{NC}=-1.481$ MeV per nucleon.
Thus both mixed shifts are attractive even before the field
can respond. Pilot and production magnitudes agree within $0.04\%$.
These channel energies and the converged total energies are distinct
observables. Their difference cannot isolate field readjustment.

\section{Numerical checks and scope}\label{sec:checks}
At $\rhozero$, both grids give $F_N\simeq93.44\%$ for calibrated
UIX. On the finer grid, restoring the original strengths reduced
$|M|$ by about $7.5\%$ and raised $F_N$ by $0.29$ percentage points.
The refinement increased $J_{\max}$ from 7 to 8 and the root-search
mesh from 257 to 513 points.

The calibrated UIX radial transform had a maximum relative
Frobenius error of $1.68\times10^{-15}$ across 42 blocks.
Field residuals stayed below $2\times10^{-5}\,\MeV$ for all eight
settings with both strength sets. In refined case $100$ with
original strengths, one further iteration reduced the discrepancy
with the archived solver from $1.78\times10^{-7}$ to
$6.85\times10^{-8}\,\MeV$, below the $10^{-7}\,\MeV$ threshold.
On the refined grid only the four $n=1$ cases require a
principal-value correction. To estimate the direct pole contribution
to $M$, we integrate the isolated pole term over occupied pairs on
each converged spectrum and take the same mixed difference as in
Eq.~\eqref{M}. At $\rhozero$ this gives about $-1.93$ eV per nucleon.

These checks keep the AV18 spectator correlations fixed. They
do not test the feedback from updating them during the BHF
iteration as in Ref.~\cite{zuo04}.

\paragraph*{Data availability.}
The numerical data supporting the findings of this study, including
the unrounded energies for all eight transition settings, are available
from the corresponding author upon reasonable request.